\documentclass[letterpaper,journal]{IEEEtran}
\usepackage{amsmath,amssymb}
\newcommand{\E}{\mathbb E}
\newcommand{\ind}{\mathbf 1}
\newcommand{\atanh}{\operatorname{atanh}}
\newtheorem{prop}{Proposition}
\usepackage{graphicx}
\begin{document}
\title{Which Symbol Changes Contribute to an LLR Correction in Approximate Soft Detection?}
\author{Sergei Gorbunov\thanks{Sergei Gorbunov is an independent researcher in Espoo, Finland (e-mail: serggv91@gmail.com).}}
\maketitle
\begin{abstract}
A detector can retain every interaction involving a target symbol and still report incorrect bit probabilities. For finite alphabets and a fixed auxiliary factorization, we decompose the normalized bit log-likelihood ratio correction into signed contributions from connected disagreements between two words drawn independently from the physical and auxiliary posteriors. For binary quadratic metrics with identical linear terms, only residual couplings crossing the component boundary enter the conditional odds of its two orientations. We derive a sharp lower bound on component size and illustrate the mechanism in MIMO and SEFDM.
\end{abstract}
\begin{IEEEkeywords}
Soft-output detection, log-likelihood ratio, residual interference, channel shortening, disagreement components.
\end{IEEEkeywords}

\section{Introduction}
\IEEEPARstart{A}{n} exact soft detector sums candidate weights in each bit class. Channel shortening reduces this cost by retaining selected interactions \cite{rusek16}. If every score term involving symbol $X_i$ is retained, the physical and auxiliary laws satisfy $p(X_i\mid X_{\setminus i},y)=q(X_i\mid X_{\setminus i},y)$ for fixed observation $y$ and remaining symbols $X_{\setminus i}$. The two laws can nevertheless assign different weights to the remaining symbols and thus yield different marginal bit log-likelihood ratios (LLRs).

Soft receivers use trainable BCJR recursions \cite{train}, learning-aided multiple-input multiple-output (MIMO) detection \cite{las}, and multicarrier message passing \cite{mp}. We isolate metric error by summing exactly under both models.

Dominant error events identify competing paths \cite{mot}. For faster-than-Nyquist signaling, Zhang et al.~\cite[eq.~(64)]{zhang} show how residual interference projected onto the difference between a transmitted path and a competitor can reverse their ordering. They also relate excessive confidence in wrong decisions to rate loss at high signal-to-noise ratios.

An interaction with equal values on two paths cancels in their score difference. A bit LLR involves all paths in both bit classes. Even if both best scores stay fixed, changes to other paths can shift the odds. Which cancellations survive this summation?

Scalar calibration conditions on the reported LLR \cite{szcz}. Our aim is to trace the discrepancy between two metrics at a fixed observation. Kudekar and Macris \cite{km} expand correlations using two copies of a common measure. We draw one word from each posterior and, when the target bits disagree, record which draw supplied the positive label. The auxiliary graph determines which symbol changes must be considered together, while the residual score determines which of the two competing configurations is favored. This yields a signed decomposition and, for binary pair models with matched fields, a sharp lower bound on the size of contributing components.

\section{From a Metric Error to a Bit Correction}
Consider a known linear channel
\begin{equation}
 W=FX+Z,\qquad Z\sim\mathcal{CN}(0,N_0 I),
\end{equation}
with independent noise and a uniform input on a finite product alphabet. Fix $W=w$, write $G=F^HF$, $y=F^Hw$, and let $A$ be a Hermitian approximation to $G$. For example, a band approximation sets $A_{jk}=0$ for $|j-k|>\nu$ and retains the other entries. With $D=G-A$, the matched-filter observation satisfies
\begin{equation}
 F^HW=AX+DX+F^HZ.
\end{equation}
The residual $DX$ depends on the transmitted word. To see the consequence for detection, keep $y$ fixed and compare the log metrics, up to constants independent of $x$,
\begin{align}
 a(x)&=(2\operatorname{Re}(x^Hy)-x^HAx)/N_0,\\
 s(x)&=a(x)+r(x),\qquad r(x)=-x^HDx/N_0.
\end{align}
Thus the score error depends on the candidate word. More generally, let $s,a$ be finite real scores on the same product alphabet, $r=s-a$, and $p\propto e^s$, $q\propto e^a$ the physical and auxiliary posteriors at fixed $w$.

\subsection{Comparing the two bit classes}
Let $B_i(X_i)\in\{-1,+1\}$ label a bit with both values possible. Write $p_i,q_i$ for its positive probabilities under $p,q$ and $L_s,L_a$ for the log odds. Since $p(x)\propto q(x)e^{r(x)}$, exponential reweighting \cite{zw} within each bit class gives
\begin{equation}
 \Delta L_i=L_s-L_a
 =\log\frac{\E_q[e^{r(X)}\mid B_i=+1]}
                {\E_q[e^{r(X)}\mid B_i=-1]}.
\end{equation}
The averages conceal which symbols change together. Pairing words from opposite bit classes exposes these changes while preserving the exact correction. To see how such pairs arise, combine the log odds
\begin{equation}
 \Delta L_i=\log\frac{p_i}{1-p_i}-\log\frac{q_i}{1-q_i}
 =\log\frac{p_i(1-q_i)}{(1-p_i)q_i}.
\end{equation}
Each product is a joint probability if we draw $S\sim p$ and $T\sim q$ independently at the fixed observation. Let $E_i^+$ denote the event that $(B_i(S_i),B_i(T_i))=(+1,-1)$, and $E_i^-$ the reverse. Then
\begin{align}
 \Pr(E_i^+)&=p_i(1-q_i),&
 \Pr(E_i^-)&=(1-p_i)q_i,\\
 \Delta L_i&=\log\frac{\Pr(E_i^+)}{\Pr(E_i^-)}.
 \label{odds}
\end{align}
Condition on disagreement $E_i=E_i^+\cup E_i^-$. The ratio is unchanged, so $\Delta L_i$ is the log odds that the physical draw supplied the positive label.

To add contributions across a partition of $E_i$, we need a quantity that averages linearly and determines the odds. With $P_\pm=\Pr(E_i^\pm)$, the normalized difference $(P_+-P_-)/(P_++P_-)$ does both. It is the conditional mean of the sign $B_i(S_i)$, so \eqref{odds} gives
\begin{equation}
 \tanh(\Delta L_i/2)=\E[B_i(S_i)\mid E_i]. \label{first}
\end{equation}
The cancellations visible in this mean depend on how we group the pairs.

\section{Conditioning on a Collective Alternative}
On $E_i$, reveal the two complete words without saying which came from which model. Call the word with positive target label $x$ and the other $y'$. The two assignments have odds
\begin{equation}
 \frac{p(x)q(y')}{p(y')q(x)}=\exp\{r(x)-r(y')\}.
 \label{whole}
\end{equation}
Conditioning on the two words in this way suffices for \eqref{first}. To see what it obscures, suppose both scores split over independent blocks $U,V$ with $i\in U$. For $g=s,a$, the total weight of either bit class factors as
\begin{equation}
 \sum_{x:B_i(x_i)=\pm1}e^{g(x)}
 =\left(\sum_{x_U:B_i(x_i)=\pm1}e^{g_U(x_U)}\right)
 \sum_{x_V}e^{g_V(x_V)} .
\end{equation}
The last factor cancels in both bit odds. Yet the log ratio in \eqref{whole} contains $r_V(x_V)-r_V(y'_V)$, where $r_V=s_V-a_V$. Fixing the assignment of $V$ removes this term within each comparison. Can we do the same when the physical model couples the blocks?

For a fixed block $U$ containing $i$, keep the two exteriors fixed and leave the assignment of the two interior words open. Write $(S',T')$ for the other assignment, obtained by interchanging $S_U$ and $T_U$. The conditional log odds of the observed assignment against the other are
\begin{align}
 \log\frac{p(S)q(T)}{p(S')q(T')}
 &=r(S)-r(S')+\delta_U,\label{split}\\
 \delta_U&=a(S)+a(T)-a(S')-a(T').\nonumber
\end{align}
Even if $p=q$, the assignment can be biased by $\delta_U$. We require cancellation factor by factor so the block can be chosen from the auxiliary graph and the disagreements alone, without relying on numerical compensation between factors.

Start with $U=\{i\}$. For example, consider an auxiliary interaction $K_{ij}x_ix_j$ between real symbols. The difference between the two sums of auxiliary scores due to this term is
\begin{align}
 &K_{ij}(S_iS_j+T_iT_j-T_iS_j-S_iT_j)\nonumber\\
 &\qquad=K_{ij}(S_i-T_i)(S_j-T_j).
\end{align}
If $S_j=T_j$, this term vanishes. Otherwise, the auxiliary interaction itself can favor an assignment even when $r=0$. Exchanging $(S_i,S_j)$ and $(T_i,T_j)$ as intact blocks restores cancellation. Now the same question arises at the other neighbors of $j$.

\subsection{Closure under auxiliary factors}
Fix a factorization $a(x)=\sum_f a_f(x_f)$, where $f$ is a set of sites. In the auxiliary graph $H$, two sites are adjacent if they share a factor. Mark $\mathcal D=\{j:S_j\ne T_j\}$ using symbol disagreement, including changes that preserve a bit label. Starting at $i$, include every disagreeing argument of every factor touching the growing block. Repeating until no site is added gives the component $C_i$ of $i$ in $H[\mathcal D]$.

Every closed block containing $i$ must contain all marked paths from $i$, and their union is closed. Thus $C_i$ is minimal under this rule. Special factor symmetries may allow smaller exchanges.

\begin{figure}[!t]
\centering
\setlength{\tabcolsep}{4pt}
\begin{tabular}{c|c|ccc|cc|cc}
Site&1&2&$\mathbf 3$&4&5&6&7&8\\ \hline
$S$&$+$&$+$&$-$&$+$&$+$&$+$&$-$&$+$\\
$T$&$+$&$-$&$+$&$-$&$+$&$+$&$+$&$-$\\ \hline
$S'$&$+$&$-$&$+$&$-$&$+$&$+$&$-$&$+$\\
$T'$&$+$&$+$&$-$&$+$&$+$&$+$&$+$&$-$
\end{tabular}
\caption{Two orientations $(S,T)$ and $(S^\prime,T^\prime)$ on a nearest-neighbor auxiliary chain. Starting at site 3, the exchange reaches sites 2 and 4. Agreement at 1 and 5 stops it. Sites 7 and 8 disagree but keep their original entries. A full exchange would also reverse this second group.}
\label{chainfig}
\end{figure}

Component exchanges appear in disagreement percolation \cite{vdberg93}, \cite{vdberg94}, correlation identities \cite{ahp}, and cluster moves within a model \cite{houdayer01} or across temperatures \cite{wang05}. Here we quantify the bias between the assignments in Fig.~\ref{chainfig}.

\subsection{The two orientations}
On $E_i$, set $C=C_i$ and let $\bar C$ be its complement. Record both exteriors in order and the two interior blocks as an unordered pair,
\begin{equation}
 \mathcal G_i=(C,S_{\bar C},T_{\bar C},\{S_C,T_C\}).
\end{equation}
Write $\xi=S_{\bar C}$ and $\eta=T_{\bar C}$. Name the two interior words $u,v$ by their labels, with $B_i(u_i)=+1$ and $B_i(v_i)=-1$. We know which symbols occur together within each block. Only the assignment of the blocks to the models remains unknown. Using $(u,\xi)$ for the full word with those interior and exterior entries, the possibilities are
\begin{equation}
\begin{array}{c|cc}
 \text{orientation}&S&T\\ \hline
 + &(u,\xi)&(v,\eta)\\
 - &(v,\xi)&(u,\eta).
\end{array}
\end{equation}
Both assignments preserve $\mathcal D$ and hence $C_i$. Both have positive probability because the scores are finite. There are no other assignments. Conditioning instead on unordered pairs at individual sites would generally allow several ways of assembling the two blocks.

\section{From Conditional Odds to the Correction}
Before conditioning, each ordered pair has probability $p(S)q(T)$. Restricting this product law to the two orientations gives weights
\begin{align}
 w_+&=\exp\{a(u,\xi)+a(v,\eta)+r(u,\xi)\},\\
 w_-&=\exp\{a(v,\xi)+a(u,\eta)+r(v,\xi)\}.
\end{align}
A factor disjoint from $C$ keeps its two values. In a factor meeting $C$, every exterior argument agrees across the words by closure. Reversing the orientation therefore interchanges the two values of that factor. Summing gives
\begin{equation}
 a(u,\xi)+a(v,\eta)=a(v,\xi)+a(u,\eta).
 \label{preserve}
\end{equation}
Thus $\delta_{C_i}=0$ in \eqref{split}. The orientation LLR is
\begin{equation}
 \Lambda_i=\log\frac{\Pr(E_i^+\mid\mathcal G_i,E_i)}
                 {\Pr(E_i^-\mid\mathcal G_i,E_i)}
 =\log\frac{w_+}{w_-}. \label{local}
\end{equation}
The auxiliary terms cancel in the ratio. Both residuals use $\xi$ because the physical exterior stays fixed when the orientation changes. Thus the auxiliary factors specify which symbols move together under the closure rule, while the residual determines which orientation is favored.

\subsection{Averaging conditional means}
The conditional mean of the sign is $(w_+-w_-)/(w_++w_-)=\tanh(\Lambda_i/2)$. To recover the global odds, let $\gamma$ range over possible values of $\mathcal G_i$ on $E_i$. The law of total probability gives
\begin{align}
 &\Pr(E_i^+\mid E_i)-\Pr(E_i^-\mid E_i)\nonumber\\
 &\quad=\sum_\gamma \Pr(\mathcal G_i=\gamma\mid E_i)
 \frac{w_+(\gamma)-w_-(\gamma)}{w_+(\gamma)+w_-(\gamma)}.
\end{align}
The left side is the mean in \eqref{first}. Each fraction on the right is the conditional mean just computed. Inverting the hyperbolic tangent proves the following result.

\begin{prop}[Conditional orientation identity]
Let $S\sim p$ and $T\sim q$ be independent, with finite log scores $s$ and $a$ on a finite product alphabet. Fix any factorization of $a$. Given $E_i$ and $\mathcal G_i$, the orientation of the target disagreement component has conditional log odds
\begin{equation}
 \boxed{\Lambda_i=r(u,\xi)-r(v,\xi).}
\end{equation}
Here $u$ carries the positive label, $v$ the negative label, and $\xi$ is the physical exterior. The bit-LLR correction is
\begin{equation}
 \boxed{\Delta L_i=2\atanh\!\left(
 \E[\tanh(\Lambda_i/2)\mid E_i]\right).}
 \label{average}
\end{equation}
Moreover, $p_i-q_i=\Pr(E_i)\tanh(\Delta L_i/2)$.
\end{prop}
The last identity follows by $p_i(1-q_i)-(1-p_i)q_i=p_i-q_i$. In \eqref{average} we average conditional means before converting to log odds. A residual term common to both orientations cancels in \eqref{local} but can change the weight of the pair.

\emph{Remark 1 (Component exchange).}
Exchanging the blocks on $C_i$ preserves the disagreement set and hence $C_i$. This involution pairs the terms on $E_i$ into two-element orbits, one per value of $\mathcal G_i$. By \eqref{preserve} the within-orbit log weight ratio, positive orientation first, is $\Lambda_i$. Averaging over orbits with weights proportional to $w_++w_-$ recovers \eqref{average}.

For the boundary calculation below, it is useful to start from either orientation. With $S'=(T_C,S_{\bar C})$, the difference $r(S)-r(S')$ equals $\Lambda_i$ if $B_i(S_i)=+1$ and $-\Lambda_i$ otherwise. Oddness of $\tanh$ gives
\begin{equation}
 \tanh(\Lambda_i/2)=B_i(S_i)
 \tanh\!\left(\frac{r(S)-r(S')}{2}\right).
\end{equation}

\subsection{Signed contributions by component}
To identify which sets of symbols contribute, group the conditional means in \eqref{average} by $C_i$. For each possible component $C$, define
\begin{align}
 z_i(C)&=\frac{\Pr(E_i^+,C_i=C)-\Pr(E_i^-,C_i=C)}
                  {\Pr(E_i)}\nonumber\\
 &=\E[\ind_{\{C_i=C\}}\tanh(\Lambda_i/2)\mid E_i],\\
 \tanh(\Delta L_i/2)&=\sum_{C\ni i}z_i(C). \label{classes}
\end{align}
Any partition of $E_i$ gives a signed sum. Proposition~1 lets us rule out entire classes without computing their probabilities. If $r(u,\xi)=r(v,\xi)$ for every admissible pair in class $C$, then $z_i(C)=0$ regardless of its frequency. The converse fails because opposite biases can cancel.

Adding edges to $H$ preserves \eqref{preserve} but can merge components. A complete graph gives full exchange. The total correction is invariant, while its size decomposition depends on the specified graph.

\section{Residual Interactions and Component Boundaries}
If $r(x)=\sum_g r_g(x_g)$, the two words in Proposition~1 coincide outside $C$. Thus, writing $x^+=(u,\xi)$ and $x^-=(v,\xi)$,
\begin{equation}
 \Lambda_i=\sum_{g:g\cap C\ne\emptyset}
 [r_g(x^+_g)-r_g(x^-_g)].
\end{equation}
An interior factor can contribute even when it touches no exterior site. For example, on a four-level real alphabet, the product of two symbols changes from $1$ to $3$ between interior words $(1,1)$ and $(-1,-3)$. Both sites disagree. The binary case has an additional symmetry.

\subsection{A boundary formula}
Take $x_j\in\{-1,+1\}$, $B_i(x_i)=x_i$, and write the residual, up to a constant, as
\begin{equation}
 r(x)=\sum_j h_jx_j+\sum_{j<k}J_{jk}x_jx_k,
 \quad J_{kj}=J_{jk},\quad J_{jj}=0 .
\end{equation}
For the channel in Section II, $h_j=0$ and $J_{jk}=-2\operatorname{Re}(D_{jk})/N_0$ for $j\ne k$.

On $C=C_i$, disagreement implies $S'_j=-S_j$. Outside $C$, $S'_j=S_j$. Internal products acquire two minus signs and external products are unchanged. Hence

\begin{equation}
 \boxed{\frac{r(S)-r(S')}{2}
 =\sum_{j\in C}h_jS_j+
 \sum_{\substack{j\in C\\k\notin C}}J_{jk}S_jS_k.}
 \label{boundary}
\end{equation}
In the positive orientation the left side equals $\Lambda_i/2$. In Fig.~\ref{chainfig}, component exchange reverses only endpoint 4 of $(4,7)$, whereas full exchange reverses both. An omitted coupling $(6,8)$ behaves oppositely. The two comparisons thus expose different interactions.

\subsection{Minimum size and its attainment}
Assume henceforth that $h=0$. If all couplings at $i$ are retained, the singleton $\{i\}$ contributes zero. A larger component can still reach an omitted edge. How many symbols must disagree for this to happen?

For any target, let $\mathcal R$ be the set of endpoints of nonzero residual edges. Define $d_i$ as the shortest distance in $H$ from $i$ to $\mathcal R$, with $d_i=\infty$ if no endpoint is reachable.
\begin{prop}[Minimum contributing size]
If $z_i(C)\ne0$, then $C$ separates the endpoints of at least one residual edge and $|C|\ge d_i+1$.
\end{prop}
\begin{IEEEproof}
Without a crossing edge, \eqref{boundary} vanishes for every pair in the class. Otherwise $C$ contains an endpoint in $\mathcal R$. A connected set of $|C|$ sites contains a path from $i$ to that endpoint of length at most $|C|-1$.
\end{IEEEproof}
If $d_i=\infty$, every contribution vanishes. The following chain attains the bound at every finite positive distance.

Consider $m+1$ signs ($m\ge 2$) with target 1 and scores
\begin{equation}
 a(x)=t x_{m+1}+\sum_{j=1}^{m-1}b_jx_jx_{j+1},
 \qquad r(x)=c x_mx_{m+1}. \label{chain}
\end{equation}
The detector cuts the last link. To realize these scores take $N_0=2$, $y=t e_{m+1}$ and a real tridiagonal Gram matrix with off-diagonals $-b_1,\ldots,-b_{m-1},-c$. A sufficiently large common diagonal ensures positive definiteness and adds only a constant to the score.

Reversing the first $m$ signs preserves $a$, so $L_a=0$. We adapt the zero-field Ising path product \cite{bk} to a field at one end. Under $p$, summing out the leftmost sign gives $2\cosh b_1$ independent of its neighbor. Repeating leaves the last sign with mean $\tanh t$. Given its right neighbor, each preceding sign has mean equal to that neighbor times the hyperbolic tangent of their coupling. Thus
\begin{equation}
 \tanh(\Delta L_1/2)=\E_p[X_1]
 =\tanh t\,\tanh c\prod_{j=1}^{m-1}\tanh b_j .
 \label{product}
\end{equation}
Here $d_1=m-1$ for nonzero couplings. The only possible target components are prefixes of the first $m$ sites. Only the entire prefix $\{1,\ldots,m\}$ crosses the omitted link. It therefore supplies the whole of \eqref{product}, which is nonzero for nonzero $t,c,b_j$. The bound is attained at every positive distance.

For fixed nonzero $t,c$ and equal finite $b_j=b\ne0$, the normalized correction decays geometrically with $m$, yet only a component of size $m$ contributes. Thus a small LLR error need not have a local explanation. The omitted link creates the imbalance, and the retained links transmit it to site 1, where the residual interference is identically zero.

\subsection{Truncation by component size}
A size cutoff can discard the entire correction, as the chain illustrates. The absolute error still depends on the strength of the crossing interactions, even when $d_i=0$ at every site. Write $w(C)=\sum_{j\in C,k\notin C}|J_{jk}|$ and $M_K=\sum_{|C|\le K}z_i(C)$. By \eqref{classes}, the triangle inequality and \eqref{boundary},
\begin{align}
 |\tanh(\Delta L_i/2)-M_K|
 &\le \E[\ind_{\{|C_i|>K\}}\tanh w(C_i)\mid E_i]\nonumber\\
 &\le \Pr(|C_i|>K\mid E_i).
\end{align}
Small boundary weights can suppress frequent large components. Conversion to LLR units amplifies errors near $\pm1$. The probabilities still involve $p$, so this is a structural bound, not a low-cost estimator.

\section{Two BPSK Examples}
\begin{figure}[!t]
\centering
\includegraphics[width=.94\columnwidth]{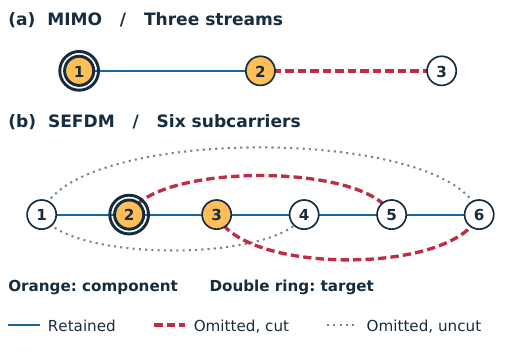}
\caption{Orange sites form the target component. Only dashed edges enter its conditional odds. Dotted edges lie outside.}

\label{apps}
\end{figure}

Both examples in Fig.~\ref{apps} retain the matched-filter vector. We compute the full LLR correction for MIMO and isolate the conditional bias of a fixed component for SEFDM.

\subsection{MIMO with all couplings at the target retained}
The shortest chain in \eqref{chain} ($m=2$) arises in a three-stream MIMO channel with real channel matrix
\begin{equation}
 F=\begin{pmatrix}1&\rho&0\\0&1&\sigma\\0&0&1\end{pmatrix},
 \qquad G=F^TF.
\end{equation}
The first and third columns are orthogonal. Their inner products with the second are $\rho$ and $\sigma$, respectively. Omitting only the pair $(2,3)$ preserves the entire first row of $G$, so $(DX)_1=0$ for every input.

For nonzero $\rho,\sigma$, the target component at stream 1 is either $\{1\}$ or $\{1,2\}$. No omitted edge meets the singleton. For the larger component it crosses the boundary at stream 2, giving $\Lambda_1=-4\sigma u_2\xi_3/N_0$ by \eqref{boundary}. Does this imbalance survive averaging?

Choose $y=(0,0,N_0t/2)^T$, possible since $F$ is invertible. Up to constants the scores satisfy
\begin{equation}
 a(x)=tx_3-\frac{2\rho}{N_0}x_1x_2,\qquad
 r(x)=-\frac{2\sigma}{N_0}x_2x_3.
\end{equation}
Under $q$, stream 3 is isolated and reversing both other signs gives $L_a=0$. Under $p$, the field on stream 3 propagates through stream 2 to stream 1. Applying \eqref{product} with $m=2$ gives the full correction
\begin{align}
 z_1(\{1,2\})&=\tanh t\,\tanh(2\rho/N_0)\tanh(2\sigma/N_0),\\
 \Delta L_1&=2\atanh\big(z_1(\{1,2\})\big).
\end{align}
Thus $t\rho\sigma\ne0$ suffices for a nonzero correction even though the residual at the target is identically zero.

\subsection{SEFDM: Cancellation and Saturation}
Receivers for spectrally efficient frequency division multiplexing (SEFDM) include trellis detection with zero-forcing equalization in fading channels \cite{rg19} and reduced-complexity demodulation for pulse-shaped signals \cite{nr24}. We use a nearest-neighbor metric to isolate two omitted couplings.

Sample the waveform in \cite[eq.~(1)]{ozan} at $N$ equally spaced points per symbol. With unit column norms, $F_{nj}=N^{-1/2}\exp(2\pi\mathrm{i}\alpha n(j-1)/N)$ for $0\le n<N$ and $1\le j\le N$. With $d=k-j$,
\begin{equation}
 G_{jk}=\frac1N\sum_{n=0}^{N-1}
 \exp(2\pi\mathrm{i}\alpha nd/N).
\end{equation}
Set $N=6$ and spacing factor $\alpha=1/2$. For nonzero even $d$ the sum vanishes. For odd $d$ the geometric sum gives $2/[N(1-e^{\mathrm{i}\pi d/N})]$, whose real part is $1/N$. For BPSK only the real parts enter the score. Retaining nearest neighbors leaves four omitted pairs, $(1,4),(2,5),(3,6)$ and $(1,6)$.

Consider target 2 and $C=\{2,3\}$. Only $(2,5)$ and $(3,6)$ cross the boundary. Since $u_2=+1$, \eqref{boundary} gives
\begin{equation}
 \Lambda_2=-\frac{4}{6N_0}(\xi_5+u_3\xi_6).
\end{equation}
Fix both exteriors to the same word with $\xi_5=\xi_6=+1$. Then $v=-u$. The component, crossing edges and boundary weight $w(C)=2/(3N_0)$ are fixed. For $u_3=-1$ the terms cancel, giving $\Lambda_2=0$. For $u_3=+1$ they reinforce, giving $\Lambda_2=-2w(C)$. Thus $|\tanh(\Lambda_2/2)|$ attains both zero and the bound $\tanh w(C)$ even at fixed mean residual power $\E_X\|DX\|^2=\|D\|_F^2$ under uniform inputs.

Let $\mathcal A$ denote the event that $C_2=\{2,3\}$ and both exteriors have the fixed values above. Put $\lambda=\Pr(u_3=+1\mid\mathcal A)$. Finite scores imply $0<\lambda<1$. Averaging their conditional means gives
\begin{equation}
 \E[S_2\mid\mathcal A]=-\lambda\tanh(2/(3N_0))<0.
\end{equation}
Thus the direction of the bias at this exterior follows without computing $\lambda$. Setting $\xi_5=\xi_6=-1$ reverses the sign. Averaging over all exteriors and components is still required for the full correction.

\section{Conclusion}
The auxiliary factorization determines which symbol changes are grouped together. The residual determines the odds within each pair, while terms that cancel in these odds can still affect the pair's weight. With binary quadratic scores and matched fields, only crossing residual couplings enter the odds. The chain attains the size bound at every positive distance. An arbitrarily small correction can require a large component, and retaining every coupling at the target does not guarantee its exact bit LLR.

\end{document}